\documentclass[submission,copyright,creativecommons]{eptcs}
\providecommand{\event}{ACL2 2026} 
\usepackage{breakurl}             
\usepackage{hyperref}
\usepackage{underscore}           
\usepackage[nocompress]{cite}

\usepackage{amsmath}
\usepackage{amssymb}
\usepackage{amsbsy}
\usepackage{hhline}
\usepackage{xcolor,colortbl}
\usepackage{mathpartir}
\usepackage{graphicx}
\usepackage{tikz}
\usetikzlibrary{arrows.meta,arrows,matrix,calc,positioning,backgrounds,fit,shapes,shadows,trees}

\tikzset{
  basic/.style  = {draw,rectangle,font=\sffamily\fontsize{12}{12}\selectfont}, 
  root/.style   = {basic, font=\sffamily\fontsize{12}{12}\selectfont, rounded corners=2pt, thin, align=center,
                   fill=orange!30},
  level 0/.style = {basic, font=\sffamily\fontsize{12}{12}\selectfont, thin, align=center, fill=blue!10},
  level 1/.style = {basic, trapezium, trapezium left angle=70, trapezium right angle=110, font=\sffamily\fontsize{12}{12}\selectfont, thin, align=center, fill=green!20},
  level 2/.style = {basic, font=\sffamily\fontsize{12}{12}\selectfont, rounded corners=2pt, thin, align=left,
    fill=yellow!30},
  level 3/.style = {basic, font=\sffamily\fontsize{12}{12}\selectfont, rounded corners=2pt, thin, align=left,
    fill=blue!20, text width=12em},
  level 4/.style = {basic, font=\sffamily\fontsize{12}{12}\selectfont, thin, align=center, 
    fill=green!30},
  level 5/.style = {basic, font=\sffamily\fontsize{12}{12}\selectfont, thin, align=center, 
    fill=orange!30},
  level 6/.style = {basic, rectangle, font=\sffamily\fontsize{12}{12}\selectfont, thin, align=center, 
    fill=cyan!20},
   boxaround/.style={draw=violet, font=\sffamily\fontsize{12}{12}\selectfont, thick, dashdotted,
     inner sep=0.8em},
  mymat/.style={
    matrix of math nodes,
    text height=2.5ex,
    text depth=0.75ex,
    text width=3.25ex,
    align=center,
    column sep=-\pgflinewidth
  },
  mymats/.style={
    mymat,
    nodes={draw,fill=#1}
  },
 >=latex
}

\usepackage{paralist}
\usepackage{boxedminipage} 
\usepackage{booktabs} 

\newcommand{\eg}{\textit{e.g.}}

\usepackage{scalerel}

\title{Arrayset Revisited}

\author{David Hardin
\institute{Collins Aerospace\\
Cedar Rapids, IA USA}
\email{david.hardin@collins.com}}

\def\titlerunning{Arrayset Revisited}
\def\authorrunning{D.S. Hardin}

\begin{document}

\maketitle

\begin{abstract}

Rust has gained significant popularity as a modern, type-safe, memory-safe, and
formally analyzable programming language.  We also see potential for Rust as 
a High-Level Synthesis (HLS) language, providing hardware/software co-assurance
for critical systems, and have crafted a Rust subset for this purpose inspired by
Russinoff's Restricted Algorithmic C (RAC), a language we have imaginatively named
Restricted Algorithmic Rust (RAR).  In this paper, we revisit an array-backed set
(technically, a multiset) data structure, suitable for hardware implementation and
previously implemented using a number of formal and semi-formal tools.  We describe 
a revised implementation of the RAR arrayset, which has allowed us to prove full 
functional correctness for arbitrary-sized backing arrays in ACL2.  We compare and
contrast the ACL2 formalization to that accomplished in Verus, an SMT-based verification
tool employing requires/ensures annotations.  Verus is used in various development efforts at
Amazon Web Services, and has been integrated into the INSPECTA Model-Based Systems Engineering
toolchain for the DARPA PROVERS program.  On the PROVERS effort, we have adopted a hybrid approach,
in which Verus establishes basic correctness properties, and an interactive theorem prover such as
ACL2 is employed as needed to discharge more difficult theorems.  We also report on progress
toward hardware synthesis capability for the INSPECTA toolchain, allowing engineers
to allocate verified system functionality to either hardware or software, and to revisit those 
allocations as differing product variants are developed from the same basic system model.

\end{abstract}

\section{Introduction}

The Rust programming language has garnered significant adoption as a modern,
type-safe, memory-safe, and formally analyzable programming language.
Amazon Web Services \cite{AWSCedarRust}, Google \cite{RustAndroid2025} and
Microsoft \cite{RustWindows} are major Rust adopters, and Rust is now an
official language for Linux kernel development \cite{RustLinux}. 
All this comes none too soon, as use of C/C++ continues
to spawn a seemingly never-ending parade of security vulnerabilities,
which continue to manifest at a high rate \cite{MSBugs} despite the
emergence and use of sophisticated C/C++ analysis tools.

Our interest in Rust stems from its potential as a hardware/software
co-assurance language.  This interest is motivated in part by emerging
application areas, such as autonomous and semi-autonomous
platforms for land, sea, air, and space, that require sophisticated
algorithms and data structures, are subject to stringent
accreditation/certification, and encourage hardware/software co-design
approaches. (For an unmanned aerial vehicle use case illustrating a formal
methods-based systems engineering environment, please consult 
\cite{case-sosp}.)  In this paper, we explore the use
of Rust as a High-Level Synthesis (HLS) language \cite{HLS}.  Most incumbent HLS
languages are a subset of C, e.g. Mentor Graphics' Algorithmic C
\cite{AlgoC}, or Vitis/Vivado HLS by Xilinx \cite{VitisHLS}. (NB: Xilinx is now
part of AMD.)  A Rust-based HLS would bring a single modern, type-safe, and
memory-safe expression language for both hardware and software realizations,
with very high assurance.

As formal methods researchers, another keen interest is in being able
to reason about application-level logic written in the imperative
style favored by industry.  Much progress has been made to this end
in recent years, to the point that developers can verify the
correctness of common algorithm and data structure code that utilizes
common idioms such as records, loops, modular integers, and the like,
and verified compilers can guarantee that such code is compiled
correctly to binary \cite{cakeml:popl14}.  Particular progress has 
been made in the area of hardware/software co-design algorithms, 
where array-backed data structures are
common \cite{hardin-co-assurance, hardin-rac}.
(NB: This style of programming also addresses one of the shortcomings 
of Rust, namely its lack of support for cyclic data structures.)

We maintain that the strong typing, memory safety, and popularity
of Rust make it a suitable candidate for an HLS.  To evaluate this
claim, as well as to enable hardware/software co-design using Rust,
we have crafted a Rust subset, inspired by Russinoff's Restricted
Algorithmic C (RAC) \cite{Russinoff2022}, which we have imaginatively 
named Restricted Algorithmic Rust, or RAR, first described in
\cite{RAR} -- indeed, this paper may be considered to be a follow-on 
to that work.  In our first implementation of a RAR toolchain, we
merely ``transpile'' (perform a source-to-source translation of) the
RAR source into RAC.  By so doing, we leverage a number of existing
hardware/software co-assurance tools with a minimum
investment of time and effort.  By transpiling  RAR to RAC, we gain
access to existing HLS compilers (with the help of some simple C
preprocessor directives, we are able to generate code for either the
Algorithmic C or Vitis/Vivado HLS toolchains).  But most importantly for
our research, we leverage the RAC-to-ACL2 translator that Russinoff
and colleagues at Arm have successfully utilized in
industrial-strength floating point hardware verification.

We have implemented several representative algorithms and data
structures in RAR, including:

\begin{itemize}
\item{a suite of array-backed algebraic data types, previously
    implemented in RAC (as reported in \cite{hardin-rac});}
\item{a significant subset of the Monocypher \cite{monocypher} modern cryptography
    suite, including XChacha20 and Poly1305 (RFC 8439) encryption/decryption,
    Blake2b hashing, and X25519 public key cryptography; and}
\item{a DFA-based JSON lexer, coupled with an LL(1) JSON parser.  
   The JSON parser has also been implemented using Greibach
   Normal Form (previously implemented in RAC, as described in
   \cite{formal-filter-synth-langsec}).}
\end{itemize}

The RAR examples created to date are similar to their RAC counterparts
in terms of expressiveness, and we deem the RAR versions somewhat
superior in terms of readability (granted, this is a very subjective evaluation).

In this paper, we will describe the development and formal verification 
of an array-based set data structure in RAR.  Along the way, we will introduce
the RAR subset of Rust, the RAR toolchain, the array-based set example,
and detail the ACL2-based verification techniques, as well as the ACL2
books that we brought to bear on this example.  It is hoped that this
explication will convince the reader of the practicality of RAR as a
high-assurance hardware/software co-design language, as well as the
feasibility of performing full functional correctness proofs of
RAR code.  We will then conclude with related and future work.

\section{INSPECTA: A High-Assurance Systems Engineering Toolchain}

\begin{figure}
  \centering
  \includegraphics[width=0.8\columnwidth]{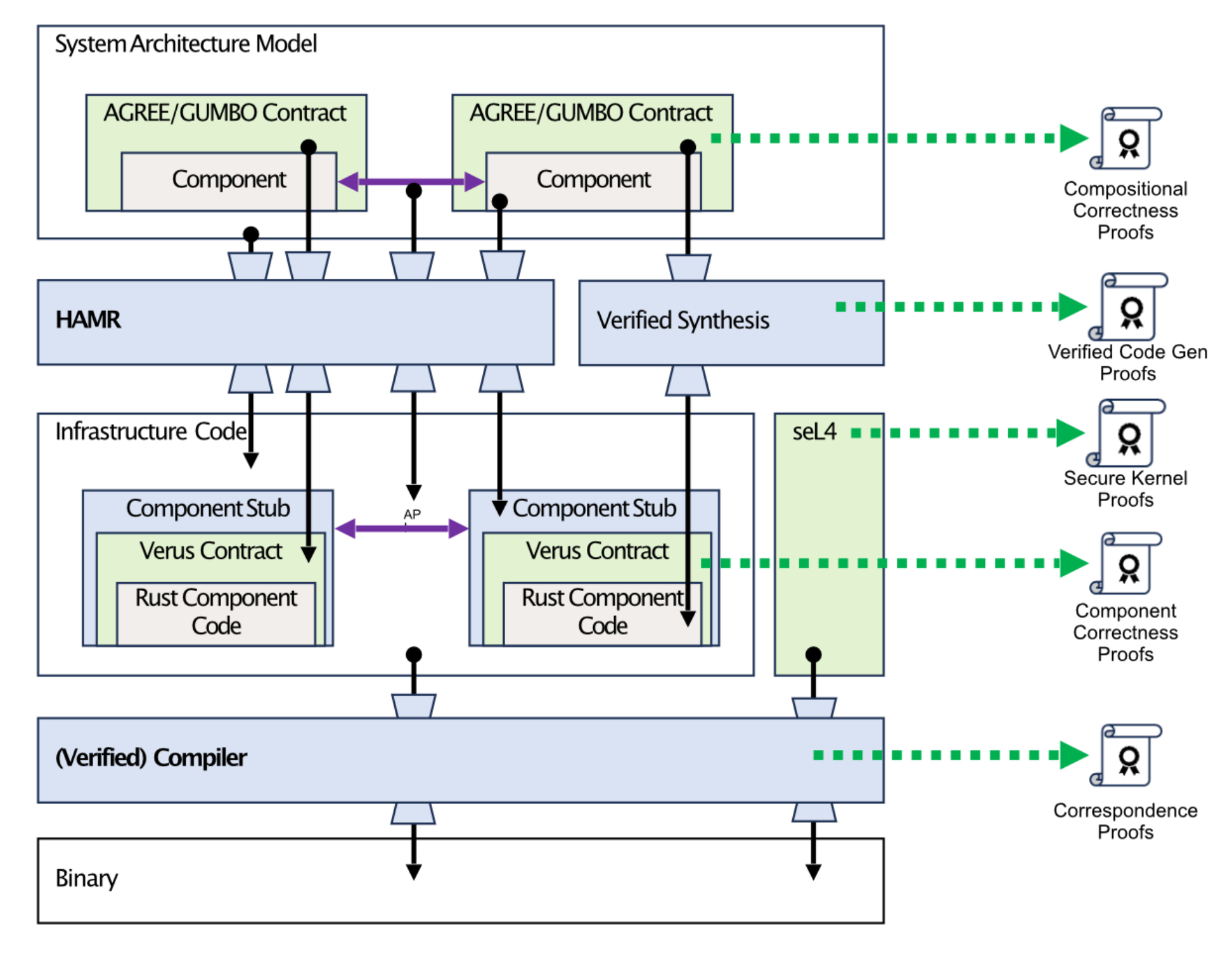}
  \caption{INSPECTA: High-Assurance System Development Layers, Tools, and Proof Artifacts.}
  \label{fig:inspecta-proof-flow}
\end{figure}

We aspire to create an integrated hardware/software co-assurance toolchain
that enables developers to input various familiar high-level
specifications, and produce verified implementations for
those specifications, in software, hardware, or a combination of the
two.  We are realizing elements of the aspirational vision on
the DARPA PROVERS (Pipelined Reasoning Of Verifiers Enabling Robust Systems)
program by way of the INSPECTA (Industrial-Scale Proof Engineering for Critical
Trustworthy Applications) toolset \cite{INSPECTA-DASC2025}.  INSPECTA integrates design,
code generation, and formal verification activities, enabling systems engineers 
to design-in resiliency for today's complex avionics systems using the SysML v2 systems modeling language.
The INSPECTA tools automatically generate skeletal implementations for SysML v2 models in a memory-safe
language (MSL), specifically Rust, allowing developers to state and prove formal properties about the system
model that can be automatically refined and reproved against the generated design in Rust.  This capability
to automatically generate verification-enhanced memory-safe language code from architecture models featuring
assume/guarantee contracts is novel, providing high assurance while saving engineering time and effort.  The
relationships amongst the various layers of the system design, the tools that allow one to proceed from the
more abstract layers to the more concrete layers, as well as the proof artifacts that can be generated at
each layer are depicted in Fig.~\ref{fig:inspecta-proof-flow}.

A fundamental aspect of the INSPECTA approach is the use of system architecture models to provide a framework for
analyzing system behavior and organizing the assurance evidence produced. Architecture modeling allows engineers to
describe the important elements of distributed, real-time, embedded systems (processors, memory, buses, processes,
threads, and data interconnections) with sufficiently rigorous semantics that can support formal reasoning.
SysML v2 is the latest general-purpose modeling language developed to facilitate Model-Based Systems Engineering (MBSE). SysML can be used to
represent system requirements, structure, and behavior, as well as specify properties that can be used to analyze
and verify the system.

Researchers at Kansas State University have developed a unique multi-platform, multi-language skeletal code
generation framework from system models, called HAMR \cite{hamr-sel4}.  HAMR can be used to automatically generate code for 
deployment for the Java Virtual Machine (primarily for host-based simulation/testing), Linux, or the verified
seL4 microkernel.  seL4 is formally verified from its high-level security properties down to its binary
implementation \cite{sel4-proof}.  Notably, seL4 features mathematically proven separation
between threads, thus providing a very high assurance foundation upon which to produce application-level
property proofs.  Recent HAMR innovations include targeting code generation for MSLs, including
precondition/postcondition annotations necessary for formal verification.  These annotations are refined from
the system-level contracts defined in the SysML v2 model.   MSLs avoid many common vulnerabilities that are
the bane of C/C++ development, and are increasingly required for high-assurance development, in the wake of
recommendations by cybersecurity agencies of the U.S.
Government \cite{nsa-memory-safe, wh-memory-safe}.  The ability to automatically generate MSL 
code from a system model helps to produce complete systems, even when MSL developers are scarce.

Recent HAMR development has targeted the Rust programming language.  Rust is a modern, high-level programming language
designed to combine the code generation efficiency of C/C++ with drastically improved type safety and memory
management features.  Additionally, HAMR supports a precondition/postcondition specification and verification tool
for Rust called Verus \cite{CMUVerus}, under development by a team of researchers led by Carnegie Mellon University.

\subsection{The SysML v2 Systems Modeling Language}

SysML v2 is the second major version of the Systems Modeling Language, a standard language for modeling systems
and their behavior \cite{SysMLv2} promulgated by the Object Management Group. It builds upon SysML v1, offering
enhanced features such as a textual representation, standard API, and improved expressiveness for modeling complex
systems, as well as a formal semantics.  SysML v1 has been adopted by industry, but mostly has been used for
requirements elicitation and documentation support.  However, the increased expressiveness of SysML v2, coupled
with the ability to interchange models with third party tools via its textual representation, enables a much
deeper integration of architectural modeling with detailed development.  The INSPECTA research team has also
pioneered the use of formally verified assume/guarantee contracts for MBSE.

\section{RAC: Hardware/Software Co-Assurance at Scale}
\label{sec:algoc}

In order to begin to realize our aspirational vision for
hardware/software co-assurance at scale, we have 
conducted several experiments employing a state-of-the-art
toolchain, due to Russinoff and O'Leary, and originally designed for use 
in floating-point hardware verification \cite{Russinoff2022}, 
to determine its suitability for the creation of
safety-critical/security-critical applications in various domains.
Note that this toolchain has already demonstrated the capability to
scale to industrial designs in the floating-point hardware design and
verification domain, as it has been used in design verifications for
CPU products at both Intel and Arm.

Algorithmic C \cite{AlgoC} is a High-Level Synthesis (HLS) language,
and is supported by hardware/software co-design environments from
Mentor Graphics, \eg, Catapult \cite{Catapult}.  Algorithmic C defines
C++ header files that enable compilation to both hardware and software
platforms, including support for the peculiar bit widths employed, for
example, in floating-point hardware design.

\begin{figure}
\center{
\begin{tikzpicture}[auto, scale=1.2]
\node[level 5] (Hdr) at (2,3.2) [shape=rectangle,draw,align=center]{Algorithmic C\\Headers};
\node[level 5] (AlgoC) at (2,1.7) [shape=rectangle,draw,align=center]
{Algorithmic  C\\Source};
\node[level 0] (C++) at (1,0) [shape=rectangle,draw,align=center]{C++\\Compiler};
\node[level 0] (HW) at (3,0) [shape=rectangle,draw,align=center]{Hardware\\Synthesis};
\node[level 2] (Xlate) at (4.7,1.7) [shape=rectangle,draw,align=center]{ACL2\\Translator};
\node[level 4] (Lemmas) at (7,3.2) [shape=rectangle,draw,align=center]{Lemmas};
\node[level 2] (ACL2) at (7,1.7) [shape=rectangle,draw,align=center]{ACL2\\Theorem\\Prover};
\node[level 4] (Proofs) at (7,0.1) [shape=rectangle,draw,align=center]{Proofs};
\draw [->,thick] (Hdr) to (AlgoC);
\draw [->,thick] (AlgoC) to (C++);
\draw [->,thick] (AlgoC) to (HW);
\draw [->,thick] (AlgoC) to (Xlate);
\draw [->,thick] (Xlate) to (ACL2);
\draw [->,thick] (Lemmas) to (ACL2);
\draw [->,thick] (ACL2) to (Proofs);
\end{tikzpicture}}
\caption{Restricted Algorithmic C (RAC) toolchain.}
\label{RAC:toolchain}
\end{figure}
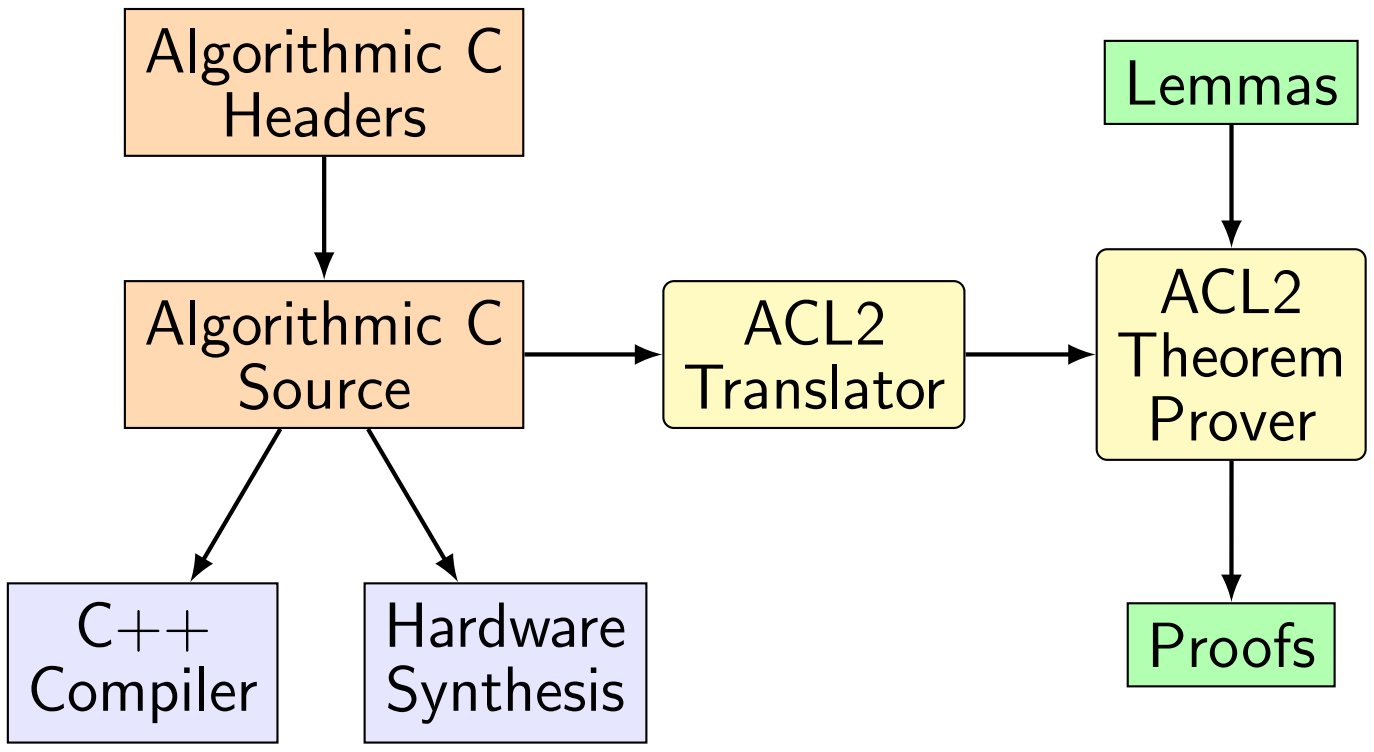

The Russinoff-O'Leary Restricted Algorithmic C (RAC)
toolchain, depicted in Fig.~\ref{RAC:toolchain}, translates a subset of
Algorithmic C source to the Common Lisp subset supported by the 
ACL2 theorem prover, as augmented by Russinoff's Register Transfer
Logic (RTL) books.

The ACL2 translator converts imperative RAC code to functional ACL2 code.
Loops are translated into tail-recursive functions, with automatic generation
of measure functions to guarantee admission into the logic of ACL2 (RAC
subsetting rules ensure that loop measures can be automatically
determined).  Structs and arrays are converted into functional ACL2
records.  The combination of modular arithmetic and bit-vector
operations of typical RAC source code is faithfully translated to
functions supported by Russinoff's RTL books.  ACL2 is able to reason
about non-linear arithmetic functions, so the usual concern about
formal reasoning about non-linear arithmetic functions does not apply.  
Finally, the RTL books are quite capable of reasoning about 
a combination of arithmetic and bit-vector operations, which is
a very difficult feat for most automated solvers.

\section{Rust and RAR}

The Rust programming language \cite{RustPL} is a modern, high-level
programming language designed to combine the code generation
efficiency of C/C++ with drastically improved type safety and memory
management features.  A distinguishing feature of Rust is that a non-scalar
object may only have one owner.  For example, one cannot assign a
reference to an object in a local variable, and then pass that
reference to a function.  This restriction is similar to those imposed
on ACL2 single-threaded objects (stobjs) \cite{stobj}, with the
additional complexities of enforcing such ``single-owner''
restrictions in the context of a general-purpose, imperative
programming language.  The Rust runtime performs array
bounds checking, as well as arithmetic overflow checking (the latter
can be disabled by a build environment setting).

In most other ways, Rust is a fairly conventional modern programming
language, with interfaces (called traits), lambdas (termed closures),
and pattern matching, as well as a macro capability.  Also in keeping
with other modern programming language ecosystems, Rust features a
language-specific build and package management system, named cargo.

\subsection{Restricted Algorithmic Rust}

As we wish to utilize the RAC toolchain as a backend in our initial
work, Restricted Algorithmic Rust is semantically equivalent to
RAC.  Thus, we adopt the same semantic restrictions as described in
Russinoff's book.  Additionally, in order to enable translation to RAC,
as well as to ease the transition from C/C++, RAR supports a
commonly used macro that provides a C-like \emph{for} loop in Rust.  
Note that, despite the restrictions, RAR code is proper Rust; it
compiles to binary using the standard Rust compiler.

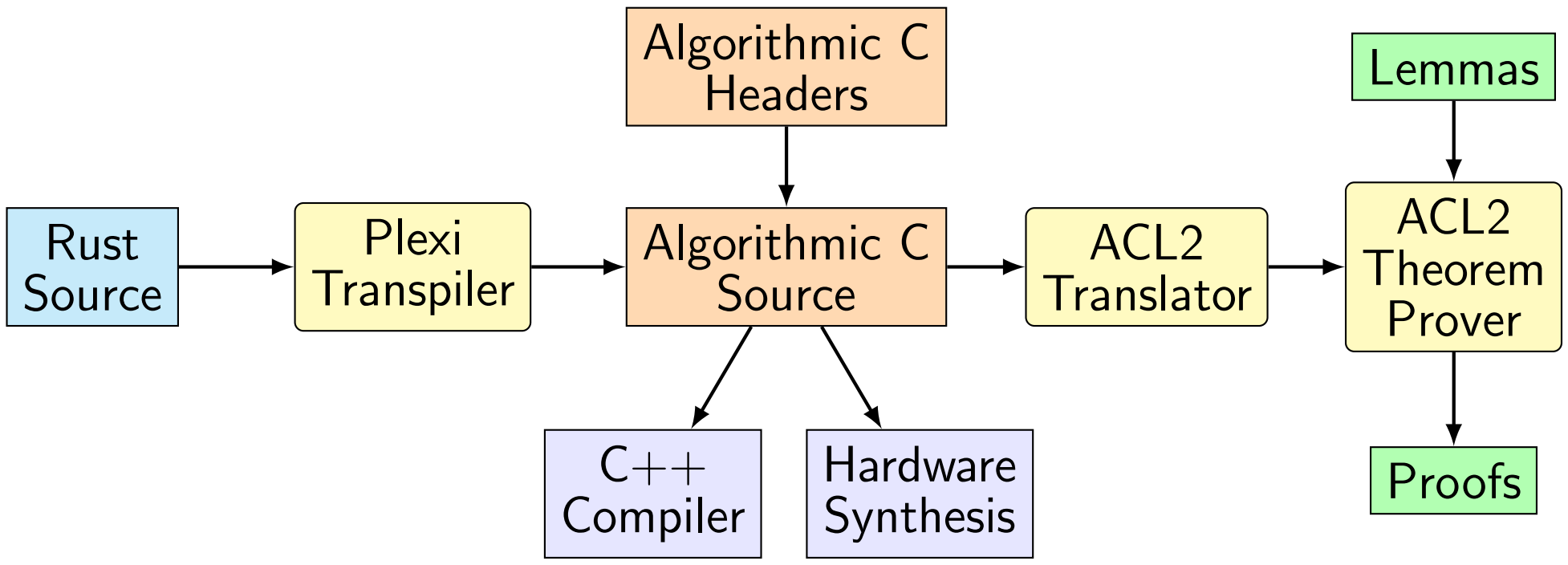
\begin{figure}
\center{
\begin{tikzpicture}[auto, scale=1.1]
\node[level 6] (Rust) at (-3.2,1.7) [shape=rectangle,draw,align=center]{Rust\\Source};
\node[level 2] (Plexi) at (-0.8,1.7) [shape=rectangle,draw,align=center]{Plexi\\Transpiler};
\node[level 5] (Hdr) at (2,3.2) [shape=rectangle,draw,align=center]{Algorithmic C\\Headers};
\node[level 5] (AlgoC) at (2,1.7) [shape=rectangle,draw,align=center]
{Algorithmic  C\\Source};
\node[level 0] (C++) at (1,0) [shape=rectangle,draw,align=center]{C++\\Compiler};
\node[level 0] (HW) at (3,0) [shape=rectangle,draw,align=center]{Hardware\\Synthesis};
\node[level 2] (Xlate) at (4.7,1.7) [shape=rectangle,draw,align=center]{ACL2\\Translator};
\node[level 4] (Lemmas) at (7,3.2) [shape=rectangle,draw,align=center]{Lemmas};
\node[level 2] (ACL2) at (7,1.7) [shape=rectangle,draw,align=center]{ACL2\\Theorem\\Prover};
\node[level 4] (Proofs) at (7,0.1) [shape=rectangle,draw,align=center]{Proofs};
\draw [->,thick] (Rust) to (Plexi);
\draw [->,thick] (Plexi) to (AlgoC);
\draw [->,thick] (Hdr) to (AlgoC);
\draw [->,thick] (AlgoC) to (C++);
\draw [->,thick] (AlgoC) to (HW);
\draw [->,thick] (AlgoC) to (Xlate);
\draw [->,thick] (Xlate) to (ACL2);
\draw [->,thick] (Lemmas) to (ACL2);
\draw [->,thick] (ACL2) to (Proofs);
\end{tikzpicture}}
\caption{Restricted Algorithmic Rust (RAR) toolchain.}
\label{RAR:toolchain}
\end{figure}

RAR is transpiled to RAC via a source-to-source translator, as
depicted in Fig.~\ref{RAR:toolchain}.  Our transpiler is based on
the \texttt{plex} parser and lexer generator \cite{plex} source code.
We thus call our transpiler \emph{Plexi}, a nickname given to a famous
(and now highly sought-after) line of Marshall guitar amplifiers of
the mid-1960s.  Plexi performs lexical and syntactic transformations
that convert RAR code to RAC code.  This RAC code can then be
compiled using a C/C++ compiler, fed to an HLS-based FPGA compiler,
as well as translated to ACL2 via the RAC ACL2 translator, as illustrated
in Fig.~\ref{RAR:toolchain}.

Recently, we have investigated the synthesis of  
Field-Programmable Gate Array (FPGA) hardware directly from
high-level architecture models, in collaboration with
colleagues at Kansas State University.  The goal of this work 
is to enable the generation of high-assurance hardware and/or
software from high-level architectural specifications expressed in
SysML V2 \cite{SysMLv2}, with proofs of correctness in ACL2.  Thus
far, we have demonstrated the integration of a transpiler from 
Slang (the Scala-like implementation language of HAMR \cite{slang})
to Xilinx Vitis/Vivado HLS, and have demonstrated the creation of a
high-level doubly-linked list data structure hosted on the FPGA fabric
of a Xilinx Zynq Ultrascale+ ZCU102 FPGA Evaluation board, as well as
successful execution of test cases for the doubly-linked
list on that hardware \cite{HAMR-HW}.  The last remaining step is to
provide a RAR-to-Slang translation pass in order to complete the 
Rust-to-FPGA path.

\section{Example: Array-Based Set}

In this section, we present a revised version of an array-based set
implementation using RAR, first reported in \cite{RAR}.  The
arrayset implementation is based on a challenge problem formulated in
SPARK, which was in turn a sanitization of source code produced from a
Simulink model created during a Collins high-assurance
development \cite{Hardin2009b}.

\subsection{Arrayset Definitions}\label{arraysetDef}

First, we present the basic RAR declaration for the Arrayset.

\begin{verbatim}
const ARR_SZ: uint = 1024;    // Can be sized up to billions

#[derive(Copy, Clone)]
struct Arrayset {
  anext: [usize; ARR_SZ],
  avals: [i64; ARR_SZ],
  free_lst: usize,
  used_lst: usize,
  err: usize,
}

fn free_head(aset: Arrayset) -> usize {
  let mut retval: usize = ARR_SZ;
  if (aset.free_lst < ARR_SZ) {
    retval = aset.anext[aset.free_lst];
  }
  return retval;
}

fn used_head(aset: Arrayset) -> usize {
  let mut retval: usize = ARR_SZ;
  if (aset.used_lst < ARR_SZ) {
    retval = aset.anext[aset.used_lst];
  }
  return retval;
}
\end{verbatim}

In this declaration, the array \texttt{avals} holds the set elements,
the \texttt{anext} array contains indices indicating the next element in 
either the free or used list, \texttt{free_lst} is the index of the last
element of the free list, and \texttt{used_lst} is the index of the
last element of the used list.  Note that indices in Rust are
normally declared to be of the \texttt{usize} type.

The ingenuity of this particular array-backed set implementation is
the use of a single \texttt{anext} array to hold both the free list
and the used list.  Each element of the \texttt{anext} array is in
one of the two lists, but not both.  In a change from the previous version
of the arrayset described in \cite{RAR}, the free list and
used list are circular.  We made this change in order to be able to
state and prove a simple, but powerful, invariant: that subsequent to
initialization, the contents of the \texttt{anext} array is some permutation
of the values 0 through \texttt{ARR_SZ - 1}, inclusive.  This means that
every element in the \texttt{anext} array can be reached in only one way,
greatly simplifying the task of proving that a given Arrayset operation
maintains the integrity of that array.

One of the jobs of the mutators \texttt{aset_init()}, \texttt{aset_add()}, 
\texttt{aset_del_head()}, and \texttt{aset_del()} is to maintain the integrity of
the free list and used list contained within the single \texttt{anext} array,
and it is a primary obligation of the verification effort to show that this is
the case.

\begin{figure}
\begin{center}
\begin{tikzpicture}[auto, scale=1.4] 
    
\matrix[mymat,anchor=west,row 2/.style={nodes=draw}]
at (0,0) 
(mat1)
{
\mathit{0} & \mathit{1} & \mathit{2} & \mathit{3} & \mathit{4} & \mathit{5} \\
0 & 2 & 1 & 4 & 5 & 3 \\
};
\matrix[mymat,right=of mat1,row 2/.style={nodes={draw,fill=gray!30}}]
(mat2)
{
\mathit{0} & \mathit{1} & \mathit{2} & \mathit{3} & \mathit{4} & \mathit{5} \\
0 & 3 & 2 & 4 & 5 & 1 \\
};
\matrix[mymats=white,anchor=west]
at (0,-2) 
(mat3)
{
X & 22 & 33 & X & X & X \\
};
\matrix[mymats=gray!30,right=of mat3]
(mat4)
{
X & X & 33 & X & X & X \\
};

\node[right=1pt of mat1-1-6.east]
  (cellindex) {\em{index}};
\node[right=0pt of mat1-2-6.east]
  (cellanext) {\bf{anext}};
\node[right=1pt of mat3-1-6.east]
  (cellavals) {\bf{avals}};

\node[above=20pt of mat1]
  (cella) {(a) Before delete.};
\node[above=20pt of mat2]
  (cellb) {(b) After delete.};
\node[above=20pt of mat1-2-2.north]
  (cellu-1) {used_lst};
\node[above=20pt of mat1-2-6.north]
  (cellf-1) {free_lst};
\node[above=20pt of mat2-2-3.north]
  (cellu-2) {used_lst};
\node[above=20pt of mat2-2-6.north]
  (cellf-2) {free_lst};

\begin{scope}[shorten <= -2pt]
\draw[->]
  (mat1-2-3.north) to [bend left=315] (mat1-2-2.north);
\draw[->]
  (mat1-2-2.south) to [bend right=45] (mat1-2-3.south);
\draw[->]
  (mat1-2-6.north) to [bend left=315] (mat1-2-4.north);
\draw[->]
  (mat1-2-4.south) to [bend right=45] (mat1-2-5.south);
\draw[->]
  (mat1-2-5.south) to [bend right=45] (mat1-2-6.south);

\draw[->,dashed]
  (cellu-1.south) -- (mat1-2-2.north);
\draw[->,dashed]
  (cellf-1.south) -- (mat1-2-6.north);

\draw[->]
  (mat2-2-2.south) to [bend right=45] (mat2-2-4.south);
\draw[->]
  (mat2-2-6.north) to [bend left=315] (mat2-2-2.north);
\draw[->]
  (mat2-2-4.south) to [bend right=45] (mat2-2-5.south);
\draw[->]
  (mat2-2-5.south) to [bend right=45] (mat2-2-6.south);

\draw[->,dashed]
  (cellu-2.south) -- (mat2-2-3.north);
\draw[->,dashed]
  (cellf-2.south) -- (mat2-2-6.north);

\end{scope}
\end{tikzpicture}
\end{center}
\caption{(a) An Arrayset data structure with contents \{33, 22\}, size = 5. \\
  (b) The Arrayset after deleting element 22.}
\label{arrayset-pic}
\end{figure}
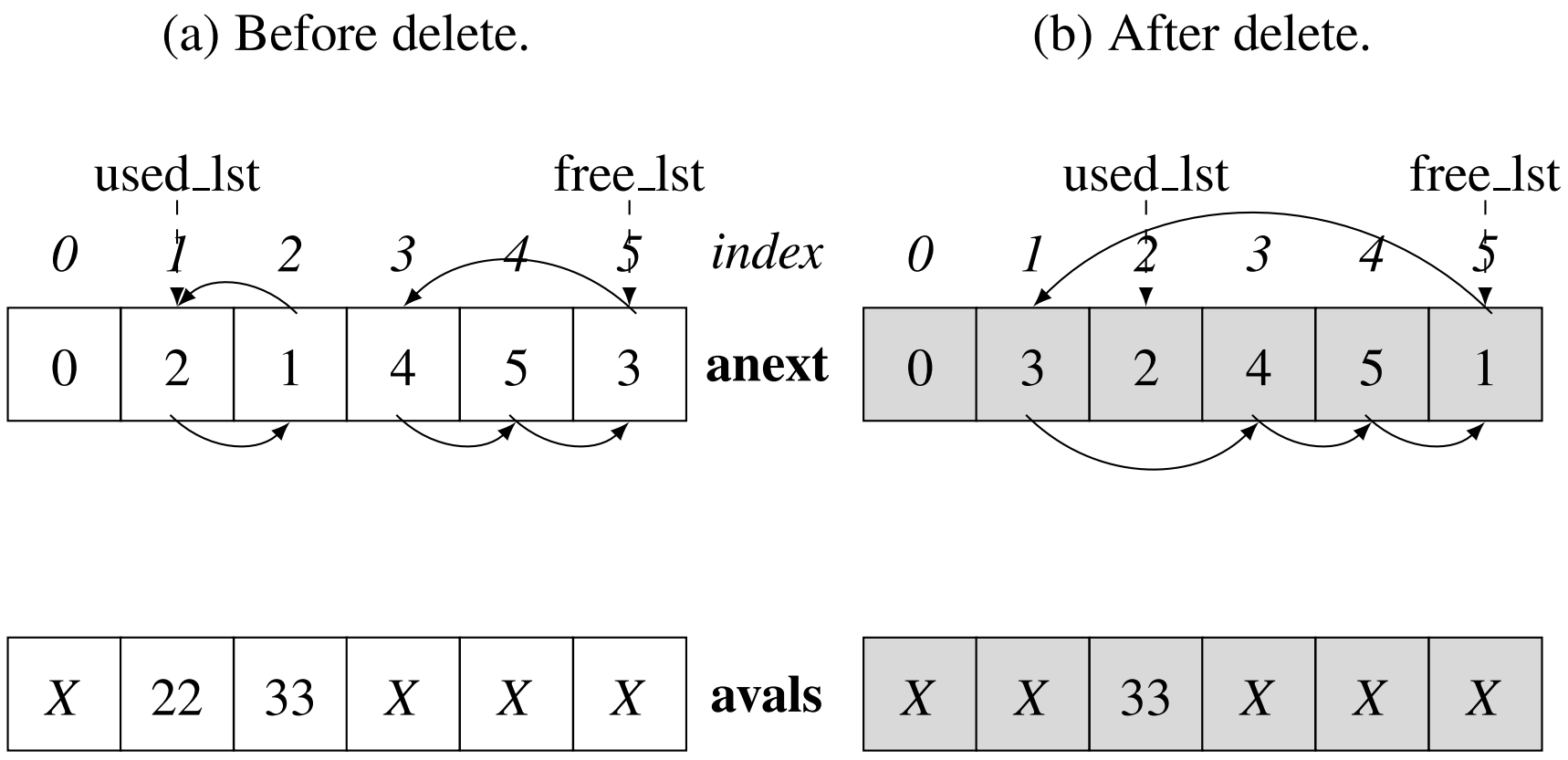

Fig.~\ref{arrayset-pic}(a) shows the state of an Arrayset of size 5 after 
some number of \texttt{aset_add} and \texttt{aset_del} operations
have been performed.  First, note that all arrays are zero-based, but
the zeroth elements are not used, as RTL uses 0 for its default (or ``none'')
value.  The \texttt{used_lst} index into the \texttt{anext} array is 1, indicating the
``tail'' of the used list, while the \texttt{free_lst} index is 5, designating the
``tail'' of the free list.  If \texttt{used_lst} or \texttt{free_lst} is 
equal to \texttt{ARR_SZ}, that indicates a null used list or free list.
Reading the \texttt{anext} array at the \texttt{used_lst} index yields the
index of the next element in the used list, the \texttt{used_head} of 2.  If we then
read the \texttt{avals} array at index 2, we get the value at the head of the used list,
specifically 33.  Reading the value in the \texttt{anext} array yields 1, the value of
\texttt{used_lst}; thus we are at the tail of the circular used list, and the corresponding
elements in the \texttt{avals} array are \{33, 22\}, the contents of the used list.
(Note that other components of \texttt{avals} have values, but as they are free elements,
those values are not shown in the Figure.)

On the other hand, to traverse the free list, we start with 
the \texttt{free_lst} index, which is 5.  Reading element 5 of 
\texttt{anext}, we get 1.  Reading index 1 of the \texttt{anext} list, we obtain 3; reading
element 3 yields 4, and reading element 4 results in 5, delivering
us back to the tail of the circular free list.

If we then execute \texttt{aset_del(22, aset)}, we obtain
the Arrayset shown in Figure \ref{arrayset-pic}(b).  As one can
readily observe, the used list is shortened by one, and the free list is
lengthened by one, all using elements from the single \texttt{anext} array.

\begin{figure*}
\hrulefill
\begin{verbatim}
fn aset_add(val: i64, mut aset: Arrayset) -> Arrayset {

  aset = aset_transfer(false, aset);  // false => free head to used head

  if (aset.err == 1) {      // no error
    aset.avals[aset.anext[aset.used_lst]] = val;
  }

  return aset;
}
\end{verbatim}
\hrulefill
\caption{\texttt{aset_add()} function in RAR.}
\label{aset-add}
\end{figure*}

The \texttt{aset_add()} function is coded in RAR as shown in
Fig.~\ref{aset-add}.  The operation of \texttt{aset_add()} is as follows.  If 
there is no room (i.e., the free list is empty), no change is made to the Arrayset.
Otherwise, \texttt{aset_transfer} (not shown) moves an element from the free list to
the used list.  If that function succeeds, it returns an index which \texttt{aset_add}
then uses to store \texttt{val} in the \texttt{avals} array.  Note that no check is
made in this particular implementation of Arrayset to determine whether the element
\texttt{val} to be added is already in the \texttt{avals} array; thus this
Arrayset is technically an ArrayMultiset.

\texttt{aset_del_head} is basically a wrapper for the \texttt{aset_transfer} function,
which transfers the head of the used list to the head of the free list.
\texttt{aset_del()} proceeds similarly to \texttt{aset_add}, although it is admittedly
a bit more complicated (see Fig.~\ref{aset-del}). \texttt{aset_del()}, in turn,
depends on the \texttt{aset_find_val_from()} function  (not shown), which searches
for an element with a given value \texttt{val} by traversing the \texttt{anext} array,
and examining values using corresponding indices into the
\texttt{avals} array.  This function actually returns an index
\texttt{previ} such that \texttt{aset.avals[aset.anext[previ]] == val},
as that index is needed for \texttt{anext} array bookkeeping.

In order to delete an element at some index, it is easiest to ``rotate'' the
used list pointer to the index before the one to be deleted, then call
the \texttt{del_head} function to do most of the work.  Since we are dealing with a set,
order is unimportant, so we do not need to restore the \texttt{used_lst} index
at the end of the \texttt{aset_del} function.

\begin{figure*}
\begin{verbatim}
fn aset_del_head(mut aset: Arrayset) -> Arrayset {

  aset = aset_transfer(true, aset);  // true => used head to free head

  return aset;
}


fn aset_del(val: i64, mut aset: Arrayset) -> Arrayset {
  let mut prev_index: usize = ARR_SZ;

  if (aset.used_lst < ARR_SZ) {
    prev_index = aset_find_val_from(aset.used_lst, val, aset);

    if ((prev_index < ARR_SZ) && (prev_index != aset.free_lst)) {

      // Rotate used pointer
      aset.used_lst = prev_index;

      aset = aset_del_head(aset);
    } else {
      aset.err = ARR_SZ;
    }
  } else {
    aset.err = ARR_SZ;
  }
  return aset;
}
\end{verbatim}
\hrulefill
\caption{\texttt{aset_del()} function in RAR.}
\label{aset-del}
\end{figure*}

\subsection{Translation to ACL2}

We use \texttt{Plexi} to transpile the RAR source to RAC (not
shown), then use the RAC translator to convert the resulting RAC
source to ACL2.  The translation of \texttt{aset_del()} appears in
Fig.~\ref{aset-del-acl2}.

\begin{figure*}
\begin{verbatim}
(DEFUND ASET_DEL (VAL ASET)
 (LET ((PREV_INDEX (ARR_SZ)))
   (MV-LET
      (PREV_INDEX ASET)
      (IF1 (LOG< (AG 'USED_LST ASET) (ARR_SZ))
           (LET ((PREV_INDEX (ASET_FIND_VAL_FROM
                              (BITS (AG 'USED_LST ASET) 63 0)
                              (BITS (SI VAL 64) 63 0)
                              ASET)))
             (MV PREV_INDEX
                 (IF1 (LOGAND1 (LOG< PREV_INDEX (ARR_SZ))
                               (LOG<> PREV_INDEX (AG 'FREE_LST ASET)))
                      (LET ((ASET (AS 'USED_LST PREV_INDEX ASET)))
                        (ASET_DEL_HEAD ASET))
                      (AS 'ERR (ARR_SZ) ASET))))
           (MV PREV_INDEX (AS 'ERR (ARR_SZ) ASET)))
     ASET)))
\end{verbatim}
\hrulefill
\caption{aset_del() function translated to ACL2 using the RAC tools.}
\label{aset-del-acl2}
\end{figure*}

The first thing to note about Fig.~\ref{aset-del-acl2} is that struct
and array `get' and `set' operations become untyped record operators,
\texttt{AG} and \texttt{AS}, respectively --- these are slight
RAC-specific customizations of the usual ACL2 untyped record operators.
Further, \texttt{IF1} is a RAC-specific  macro, and \texttt{LOG>}, \texttt{LOGAND1},
and \texttt{LOG<} are all RTL functions.  Thus, much of the proof effort
involved with RAR code is reasoning about untyped records and RTL --- 
although not a lot of RTL-specific knowledge is needed, at least in our
experience.  An additional observation to make here is
that, even though we are two translation steps away from the original
RAR source, the translated function is nonetheless quite readable,
which is a rare thing for machine-generated code.

\subsection{Arrayset Theorems}\label{arraysetThms}

Once we have translated the Arrayset functions into ACL2, we can begin
to prove theorems about the data structure implementation.  We begin by
defining some common preconditions, such as \texttt{used_lst} should
not equal \texttt{free_lst}, as well as specific preconditions related 
to used-to-free or free-to-used transfers.  A particularly useful
precondition is that the \texttt{anext} array contains no duplicates.
Given these sorts of preconditions, we can then prove functional correctness
theorems for the Arrayset operations, of the sort stated in
Fig.~\ref{aset-add-del-thms}.

\begin{figure*}
\begin{verbatim}
(defthm aset_add-val-at-used_head--thm
  (implies
   (and (asetp aset)
        (aset-free-to-used-preconditionp aset)
        (unsigned-byte-p 64 val))
   (= (si (ag (used_head (aset_add val aset))
              (ag 'avals (aset_add val aset))) 64)
      (si val 64))))

(defthm aset_del-val-at-free_head--thm
  (implies
   (and (asetp aset)
        (aset-used-to-free-preconditionp aset)
        (no-dups-anext aset)
        (unsigned-byte-p 64 val)
        (< (aset_find_val_from (ag 'used_lst aset) val aset) (ARR_SZ)))
   (= (si (ag (free_head (aset_del val aset))
              (ag 'avals (aset_del val aset))) 64)
      (si val 64)))
\end{verbatim}
\hrulefill
\caption{Sample ACL2 correctness theorems for \texttt{aset_add()} and \texttt{aset_del()}.}
\label{aset-add-del-thms}
\end{figure*}

ACL2 performs the correctness proof for \texttt{aset_add}
automatically.  The correctness proof for the \texttt{aset_del} operation is
considerably more complex, as \texttt{aset_del} makes numerous
modifications to the Arrayset data structure.  Thus, user assistance
is currently required in order to perform the correctness proof.

In an extension to the proofs performed in \cite{RAR}, we define \texttt{aset-used-list}
and \texttt{aset-free-list} functions in ACL2 (not shown) which traverse the
\texttt{anext} array from the \texttt{used_head} and \texttt{free_head} indices,
respectively, and produce lists of used and free \texttt{anext} entries, respectively.
(Note that we do not define these functions in Rust, as they are not needed for the
operation of the arrayset, but rather are for verification use only.  We then prove that
the aforementioned add and delete functions produce the expected modifications to the
used and free lists.  For example, we prove that the used list after \texttt{aset_del_head}
is the \texttt{cdr} of the used list before that operation; and that the free list after
\texttt{aset_del_head} is the \texttt{cons} of the \texttt{used_head} onto the front of the
free list before the \texttt{aset_del_head} operation, as depicted in
Fig.~\ref{used-free-list-thms}.

\begin{figure*}
\begin{verbatim}
(defthm aset_del_head-used-list--thm
  (implies
   (and (asetp aset)
        (aset-used-to-free-preconditionp aset)
        (no-dups-anext aset)
        (= (+ (len (aset-used-list aset)) (len (aset-free-list aset)))
           (1- (ARR_SZ))))
   (= (aset-used-list (aset_del_head aset))
      (cdr (aset-used-list aset)))))

(defthm aset_del_head-free-list--thm
  (implies
   (and (asetp aset)
        (aset-used-to-free-preconditionp aset)
        (no-dups-anext aset)
        (= (+ (len (aset-used-list aset)) (len (aset-free-list aset)))
           (1- (ARR_SZ))))
   (= (aset-free-list (aset_del_head aset))
      (cons (used_head aset) (aset-free-list aset)))))
\end{verbatim}
\hrulefill
\caption{Sample ACL2 used and free list correctness theorems.}
\label{used-free-list-thms}
\end{figure*}

It should not be surprising to note that the proofs of these extended theorems made 
significant use of the ACL2 proof builder.

\section{Comparison with other Automated Verification Tools}\label{comparison}

The Arrayset example has so far been subjected to automated formal
verification by two other approaches: model-checking \cite{Hardin2009b} and symbolic
execution \cite{Hatcliff2011}.  In the former case, the Arrayset
example, as well as its correctness properties, were formulated as
Simulink/Stateflow \cite{Simulink} models (indeed, this was the 
original form), and processed by the Collins Gryphon toolset 
\cite{Gryphon:CACM}.  In the particular instantiation of
the Gryphon toolset in use at the time, the backend model checker
was able to automatically establish correctness properties for the
Arrayset example, but only up to an array size of 3; beyond that,
state space explosion occurred  \cite{Hardin2009b}.

Later, John Hatcliff's team at Kansas State University utilized the
Arrayset SPARK code, automatically produced from the earlier Simulink
model by another part of the Gryphon toolchain \cite{Hardin2009b}, as a challenge
problem for their newly-developed Bakar Kiasan symbolic
execution-based formal analysis tool.  Bakar Kiasan processes
an extended SPARK contract annotation language that includes,
among other enhancements, user-defined correctness predicates 
expressed using SPARK syntax.  Bakar Kiasan was able to prove
functional correctness for the Arrayset example up to an array size of
8 before combinatorics began to overwhelm its symbolic execution
engine \cite{Hatcliff2011}.

\subsection{Rust/Verus Comparison}

These previous automated verification attempts were made several years ago; we
now wish to compare the verification capabilities of RAR with modern Rust verification tools
that utilize Satisfiability Modulo Theories (SMT) solvers on the backend.  To perform this
analysis, we chose the Rust verification tool Verus.  With Verus, programmers
express proofs and specifications using extended Rust syntax (introduced using Rust's macro
facility), allowing proofs to take advantage of Rust's high-assurance ownership restrictions.
This extended verification syntax is ``erased'' for code compilation, allowing Verus-enhanced
code to be compiled using the standard Rust compiler.  Verus is utilized in numerous
software development organizations, notably Amazon Web Services.

Like many verification-enhanced programming environments, Verus provides 
means to express formal preconditions for a given function, which provide
the needed input constraints to achieve a successful verification for that
function (expressed as \texttt{requires} blocks), as well as postconditions
that provide the output conditions (expressed as \texttt{ensures} blocks)
that can be proved to arise from the preconditions.  Verus also provides means to
express loop invariants (via \texttt{invariant} blocks within the loop bodies).

The Verus annotations for the \texttt{aset_del} function appear in
Fig.~\ref{aset-del-verus}.  The process of producing these annotations was
greatly aided by the fact that we had previously performed the ACL2 proofs,
so we knew what sorts of preconditions (\emph{requires} annotations) and
postconditions (\emph{ensures} annotations) would be needed.  Note that
in Verus, the return value from a function is referred to as \texttt{ret};
in the case of \texttt{aset_del}, ret is the returned \texttt{aset}.

\begin{figure*}
\begin{verbatim}
#[verus_spec(ret =>
  requires
    aset.free_lst > 0, aset.free_lst <= ARR_SZ,
    aset.used_lst > 0, aset.used_lst <= ARR_SZ,
    aset.anext[0] == 0,
    forall|i: int| 0 < i < aset.anext.len() ==>
                   (0 < #[trigger] aset.anext[i] < ARR_SZ),
    aset.anext@.no_duplicates(),
    aset.used_lst != aset.free_lst,
    aset.err == 1,
  ensures
    ret.free_lst > 0, ret.free_lst <= ARR_SZ,
    ret.used_lst > 0, ret.used_lst <= ARR_SZ,
    ret.anext[0] == 0,
    ret.anext.len() == ARR_SZ,
    forall|i: int| 0 < i < ret.anext.len() ==>
                   (0 < #[trigger] ret.anext[i] < ARR_SZ),
    ret.avals.len() == ARR_SZ,
    ret.anext@.no_duplicates(),
    ret.used_lst != ret.free_lst,
    (ret.err == 1) ==>
     (aset.avals[ret.anext[ret.free_lst as int] as int] == val),
)]
\end{verbatim}
\hrulefill
\caption{aset_del() Verus annotations.}
\label{aset-del-verus}
\end{figure*}

We were pleasantly surprised that Verus proofs could scale to arbitrarily large array
sizes; we tried \texttt{ARR_SZ} values up to a billion with no problems.  The second
source of surprise was that Verus could readily prove not only the equivalent
of the correctness proofs of Fig.~\ref{aset-add-del-thms}, but also that the
\texttt{aset_add} and \texttt{aset_del} operations resulted in an \texttt{anext}
array with no duplicates.  We are currently in the process of proving the
full suite of correctness results in Verus that we have proved in ACL2.
Challenges include the relative lack of support for reasoning about
permutations in Verus, lack of support for concrete counterexamples, as well as some
awkwardness in moving amongst array/sequence/multiset/etc. representations.  It is
also not yet clear how easy it will be to state and prove the various used list
and free list theorems in Verus.  It is likely that we will need to craft versions of
these functions that operate on a Rust \texttt{Seq} sequence type, which is analogous
to a Lisp list.  Verus includes significant support for reasoning about \texttt{Seq} types,
but it cannot match the verification support that ACL2 provides for Lisp lists.

\section{Conclusion}\label{Conclusion}

We have developed a prototype toolchain to allow the Rust
programming language to be used as a hardware/software co-design
and co-assurance language for critical systems, standing on the shoulders of 
Russinoff's team at Arm, and all the great work they have
done on Restricted Algorithmic C.  We have demonstrated the ability to
establish the correctness of several practical data structures commonly found
in high-assurance systems (\eg, array-backed singly-linked lists,
doubly-linked lists, stacks, and deques) through automated formal verification,
enabled by automated source-to-source translation from Rust to RAC to
ACL2, and we detailed the specification and verification of one such
data structure, an array-backed set.  We have also successfully
applied our toolchain to cryptography and data format filtering
examples typical of the sorts of algorithms that one encounters in
critical systems development.

We have revisited the crafting and verification of an array-backed set using
the RAR toolchain, and have now created a complete set of correctness theorems
for that data structure using the ACL2 theorem prover.  The basic Arrayset
approach was developed many years ago, and verification attempted using
various techniques over the years.  We have thus been able to compare
the scalability and usability of several verification techniques, including
model-checking, symbolic execution, as well as ACL2.  Historically, the
model-checking and symbolic execution approaches were able to prove correctness 
for small array sizes (up to 3, and up to 8, respectively), but state
space explosion did not allow them to go beyond that.  While the ACL2
proof efforts required a fair amount of human labor in order to
achieve the Arrayset formalization and proofs, now that this effort
has been made, additional proof efforts involving similar data
structures should proceed more quickly.

Recently, we have begun to evaluate the Verus Rust verification tool,
which utilizes an SMT solver on its backend, on the Arrayset verification
problem.  Thus far, Verus demonstrates significant improvement in both
scalability and usability, and we will continue this evaluation in future work.
In other future work, we will work with our colleagues at Kansas State University
on the direct synthesis and verification of FPGA hardware from RAR source code.

\section{Acknowledgments}\label{Acknowledgments}

This work was funded by DARPA contract HR00111890001\footnote{Distribution Statement ``A'' (Approved for Public Release, Distribution Unlimited).}. The
views, opinions and/or findings expressed are those of the authors
and should not be interpreted as representing the official views or
policies of the Department of Defense or the U.S. Government.

Many thanks to Mike Whalen of Amazon for formulating the original
version of the Arrayset example while a Collins employee; to John
Hatcliff of Kansas State University for taking on the Arrayset 
example as a challenge problem for his symbolic execution framework; to
Matt Kaufmann, then at the University of Texas at Austin, for
his help on the earlier stobj-based version of the Arrayset code;
to David Russinoff of Arm for answering questions about the RAC toolchain;
to Bryan Parno at Carnegie Mellon University for his help with the Verus
toolchain; and to Robby of Kansas State University for his ongoing work to further our
hardware/software co-assurance efforts.  Thanks also go to the anonymous reviewers
for their insightful comments.

\bibliographystyle{eptcs} 
\bibliography{biblio}

\end{document}